\documentclass{article}
\pdfoutput=1

\usepackage[utf8]{inputenc}
\usepackage{graphicx} 
\usepackage{subcaption}
\usepackage{float}
\usepackage{amsmath}
\usepackage{amsfonts}
\usepackage{titlesec}
\usepackage{amssymb}
\usepackage{amsthm}
\usepackage{dsfont}
\usepackage{booktabs}
\usepackage{enumitem}
\usepackage[verbose,a4paper,tmargin=35mm,bmargin=25mm,lmargin=28mm,rmargin=28mm]{geometry}
\usepackage{xcolor}
\usepackage{authblk}
\usepackage[normalem]{ulem}

\newcommand{\C}{\mathbb{C}}
\newcommand{\ci}{\mathrm{i}} 

\newcommand{\sss}{\text{\tiny SS}}
\newcommand{\ID}{\text{\tiny ID}}
\newcommand{\HD}{\text{\tiny HD}}
\newcommand{\LD}{\text{\tiny LD}}
\newcommand{\cs}{\text{cs}}

\newtheorem{theorem}{Theorem}[section]

\newtheorem{remark}[theorem]{Remark}

\title{ Bright localized solutions to the driven-dissipative defocusing nonlinear Schrödinger equation in  (2+1)D\thanks{
 J. W\"arneg{\aa}rd acknowledges support by the Knut and Alice Wallenberg Foundation KAW 2021.0266.}}

\author[$\dag$]{Johan Wärnegård}
\author[$\ddag$]{Qiang Du}

\affil[$\dag$]{{\small Mathematical Sciences, Chalmers University of Technology, Gothenburg, Sweden}}
\affil[$\ddag$]{{\small Department of Applied Physics and Applied Mathematics, and Data Science Institute, Columbia University, New York, NY 10027, USA}}

\begin{document}

\maketitle

\begin{abstract}
We study the dynamic formation,  stability, and asymptotic decay of exponentially localized bright traveling-wave solutions to the resonantly driven-dissipative cubic Nonlinear Schrödinger Equation (NLSE) with defocusing nonlinearity in $2+1$ dimensions. These radially symmetric solutions exist in the bistable regime, travel with the driving field, and feature a peak density below the homogeneous high-density state. Spectral analysis of the Bogoliubov–de Gennes operator, corroborated by direct two-dimensional numerical simulations, shows that these solitons are stable against azimuthal perturbations but possess a single unstable radial mode. Numerical continuation across the parameter space demonstrates that as the peak density approaches the high-density state, the growth rate of the dominating radial mode becomes  small, resulting in long-lived metastable structures. Finally, we demonstrate their dynamical excitation from a steady-state flow past an obstacle in a finite-width channel. By tuning the obstacle's geometry, an intermediate-density wake is induced that, upon slight perturbation, pinches off to shed a propagating bright circular soliton.

\end{abstract}
\newpage

\section{Introduction}
The driven-dissipative cubic nonlinear Schr\"{o}dinger equation appears in multiple fields of physics. In the  study of quantum fluids of light, a field synthesizing nonlinear optics and condensed matter physics, the equation is typically referred to as the driven-dissipative (or generalized) Gross-Pitaevskii equation (GPE) \cite{RevModPhys}. Here, it describes the macroscopic wavefunction of polaritons, which are quasi-particles arising from the coupling of light (photons) and matter (electron-hole pairs).  In the standard polariton setting, the equation is posed in up to $2+1$ dimensions and the nonlinearity is strongly defocusing. Quantum fluids of light have garnered significant attention due to their strong nonlinear and macroscopic quantum effects \cite{RevModPhys, kasprzak2006bose, PolaritonSuperfluidity, bloch2022non, Bloch}. In nonlinear optics, on the other hand, the equation is most commonly known as the Lugiato-Lefever equation (LLE), where it models temporal dynamics of light in fiber rings and microresonators (1+1 dimensions), or spatial pattern formation in macroscopic Kerr cavities (1+1 or 2+1 dimensions) \cite{herr2014temporal, lugiato2018lugiato, oppo2024theory, Kippenbergetal2018}. In this context, the physical nonlinearity is comparatively weak and typically self-focusing (via the positive Kerr effect). In fact, the physical nonlinearity is commonly referred to as ``focusing" in this field, even when its mathematical role in the equation is defocusing. This conflation is largely explained by the concept of anomalous dispersion, which mathematically corresponds to a change in the sign of the second derivative (i.e., the sign of the group velocity dispersion). To further complicate matters, the normal sign in quantum fluids of light is the anomalous dispersion in optics. To avoid ambiguity, it is mathematically sound to partition these cases into an \textit{effective defocusing} regime and an \textit{effective focusing} regime. In the effective defocusing regime, the product of the dispersion coefficient and the nonlinearity is negative; conversely, this product is positive in the effective focusing regime. Hereafter, ``focusing" and ``defocusing" will implicitly refer to these effective mathematical regimes. Other relevant applications of the equation include atomic and magnon Bose-Einstein condensates \cite{borisenko2020direct,rezende2010wave}, RF-driven plasmas, long Josephson junctions, and easy-axis ferromagnets in microwave fields, where it is occasionally termed the ac-driven-damped nonlinear Schrödinger equation \cite{FocusingSoliton}.

Although there are many similarities with the conservative cubic NLSE, the drive and dissipation markedly change the dynamics. Arguably, the most salient difference is that the driven-dissipative cubic NLSE can exhibit optical bistability \cite{lugiato1987spatial}, characterized by the possibility of two stable density states for a given parameter setting. It is well established that both the conservative and the driven-dissipative cubic NLSE support solitary wave solutions, which are exponentially localized density variations that propagate without deformation (for early proofs of such solutions acting as stable attractors in the driven-dissipative case, see \cite{nozaki1984solitons}). In strict mathematical terminology such solitary waves are called solitons if they satisfy the additional requirement of perfect collision recovery. This dictates that colliding waves must emerge with their original shape and speed entirely intact, sustaining only a spatial phase shift. Such true solitons exist exclusively in perfectly integrable systems, where the countably many conservation laws constrain the waves to pass through one another unscathed \cite{ablowitz1981solitons}. In this work, however, we adopt the broader convention typical in physics, applying the term ``soliton" to solutions that 
are sometimes technically classified as solitary waves. The term is meant in the standard dissipative-optics sense of a robust localized coherent structure —often referred to as a cavity soliton or dissipative Kerr soliton in optical resonators \cite{firth2002dynamical,herr2014temporal,oppo2024theory}— without implying integrability or elastic collisions.

Solitons are classified as either bright, characterized by localized density peaks, or dark, characterized by density dips. In the (effective) focusing regime, soliton solutions are naturally bright, as the focusing nonlinearity balances the dispersion and thus prevents the spreading of the localized peak. In $1+1$ dimensions, these bright solitons are stable and exhibit the familiar hyperbolic secant profile; however, under continuous drive and dissipation, they sit atop a continuous-wave (CW) background field \cite{FocusingSoliton, herr2016dissipative}. They exist in both the monostable regime (cf. Fig. 5 in \cite{oppo2024theory}, based on \cite{firth1996optical}) as well as in the bistable regime. In the bistable regime, the peak intensity of these solitons overshoots the high-density branch of the homogeneous steady state (see, e.g., supplementary information in \cite{herr2014temporal}). Furthermore, whereas bright solitons in the conservative $2+1$-dimensional cubic focusing NLSE suffer from catastrophic wave collapse, the inclusion of drive and dissipation can prevent this collapse, yielding stable two-dimensional localized structures (see Sec. 3(a) in \cite{oppo2024theory} and \cite{firth2002dynamical}).

While Morawetz estimates preclude the existence of bright soliton solutions to the conservative defocusing NLSE \cite{tao2006nonlinear}, dark soliton solutions are well-established (see comprehensive reviews in optics \cite{kivshar1998dark} and atomic physics \cite{frantzeskakis2010dark} and the broader mathematical monograph \cite{kevrekidis2015defocusing}). Although stable in the conservative $1+1$-dimensional setting, their behavior in higher dimensions or driven-dissipative settings is more complex. For instance, in $2+1$ dimensions, extended one-dimensional density dips—dark soliton stripes— suffer from transverse  instability unless the flow is sufficiently fast \cite{kamchatnov2008stabilization}. This aptly called ``snake" instability causes the dark stripes to undulate and eventually break apart into a sequence of discrete vortex solitons with alternating topological charges, which are the canonical stable, localized, zero-velocity (2+1)D structures in the conservative defocusing regime \cite[p.~169]{kivshar1998dark}. Interestingly, altering the geometry of the dip from a straight stripe to a closed loop, thus forming a ring dark soliton (RDS), can suppress the transverse snake instability provided the dip is shallow \cite{kevrekidis2015defocusing}, though ultimately such structures expand or collapse as they propagate.

 In the static (i.e., in the absence of a potential) one dimensional driven-dissipative case, the formation of dark solitons requires a bistable regime. Here, they can be understood as a pair of interlocked switching waves, or traveling fronts, that bridge the upper and lower homogeneous steady states \cite{parra2016dark} (for early exact shock and hole solutions in unforced dissipative models such as the complex Ginzburg–Landau equation, see \cite{nozaki1984exact}). The first wave steps the intensity down from the continuous-wave background, and the second wave pulls it back up. Bound together in this way, they form a persistent, localized density dip. Recent experiments in polariton superfluids have successfully used this mechanism to suppress the snake instability and realize stable stationary dark soliton stripes \cite{claude2020taming}.

It is a natural speculation that the preclusion of bright soliton solutions in the conservative defocusing cubic NLSE extends to its driven-dissipative counterpart \cite{sich2012observation, RevModPhys} (indeed, bright polariton solitons observed in \cite{sich2012observation} relied on operating above the inflection point of the lower polariton dispersion, where the negative effective mass restores an effective focusing regime). However,  unexpected for this reason, the discovery of platicons demonstrated otherwise \cite{lobanov2015frequency}. Platicons emerge in the bistable regime of microresonators (1+1 dimensions) when two switching waves abruptly link a low-intensity background to a high-intensity upper branch. 
A cautionary remark on terminology is warranted. Strictly speaking, a single switching wave never reaches the homogeneous steady states at a finite spatial coordinate; instead, it approaches them asymptotically in what is known as a heteroclinic orbit in phase space, whereas the bound pair forming a localized platicon corresponds to a homoclinic orbit to the low-density state \cite{localized2026patterns}.

In this paper, we study a class of bright traveling-wave soliton solutions to the defocusing driven-dissipative GPE in $2+1$ dimensions. These structures are $2\text{D}$ radial generalizations of platicons.
Our analysis provides a semi-analytic approximation of a soliton profile, which serves as an effective initial guess for Newton's method. Numerical continuation can then be used to compute nearby solutions.  As parameters vary toward the boundary of the existence domain, the front expands to form a wide, flat-topped plateau close to the high-density state. Stability analysis shows that the solitons are stable with respect to azimuthal perturbations but admit an unstable radial mode. Because the growth rate of the dominant radial mode can be made small, these states can persist on long time scales.

Furthermore, we show how these $(2+1)$D circular solitons can be dynamically excited from a steady-state flow past a localized obstacle. The interaction of localized patterns with spatial inhomogeneities is a subject of growing mathematical interest \cite{localized2026patterns}. In the context of polariton fluids, recent work \cite{Aft1d} demonstrated that a Gaussian potential —when its amplitude and width are precisely tuned to critical values— can effectively stall a switching wave, causing a flow initialized in the stable high-density state to transition across the potential into the inherently unstable intermediate-density state, which then persists as an extended spatial plateau before decaying to the low-density state. Moreover, in this parameter space, the plateau length scales logarithmically with the distance to the critical parameter values. Building on this, we map this set of critical parameters and demonstrate that extending this setup to $2\text{D}$ allows a small perturbation of the potential to pinch off the metastable wake into the bright circular soliton. Remarkably, this critical set exhibits singular cusp geometries inside which the intermediate-density plateau becomes far less sensitive to small parameter fluctuations.

\section{The Mathematical Model}\label{sec:model}

Expressing the non-dimensional driven-dissipative GPE in terms of a momentum-shifted wave function, $\phi = \psi e^{-\ci k \cdot x}$, to match the driving field $Fe^{\ci k\cdot x}$ leads to the equation
\begin{align}\label{eq:ggpe_phi}
	    \ci\partial_t\phi &= \underbrace{  \big(-\frac{1}{2}\Delta -\ci k\cdot\nabla -\left(D-\frac{|k|^2}{2}\right) +|\phi|^2\big)\phi}_{H(\phi)\phi}-\ci\phi+F.
\end{align}
Here, $D>0$ is a detuning parameter, $F\in \mathbb{R}$ is the force of the driving field and $k\in \mathbb{R}^d$ its momentum. The terms have been grouped to point out that the equation consists of a Hamiltonian system plus the loss term, $-\ci\phi$, and the driving force, $F$.  If the equation is subject to translationally invariant boundary conditions along $k$ (e.g., periodic boundaries, or an infinite domain with an asymptotically uniform background), the parameter $k$ can be removed by introducing the moving frame $\phi_m(x',t) = \phi(x'+kt,t)$. This leads to the relation $\ci \partial_t \phi_m = \ci \partial_t \phi + \ci k\cdot \nabla \phi$ that cancels the advective term, leaving only two free parameters: the effective detuning $d_k = D - |k|^2/2$ and the driving force $F$. 

Driven-dissipative effects allow the cubic nonlinear equation to exhibit bistability, characterized by three possible stationary density states, of which two are stable, for a given choice of parameters. To demonstrate this, consider a spatially uniform, stationary solution $\phi \in \mathbb{C}$ of Eq. \eqref{eq:ggpe_phi}. By taking the squared modulus, we end up with a cubic polynomial equation $p_3(\rho) = F^2$, with respect to the density $\rho=|\phi|^2$, whose roots dictate the constant-density solutions. For the cubic equation to have three real-valued solutions, $p'_3(\rho)$ must have two distinct real zeros which thus gives a condition for the bistability (see Appendix for details). In order to discuss the stability of solutions, let $\phi$ denote a solution to Eq. \eqref{eq:ggpe_phi} and consider a perturbation, $\eta$, with a compact support in space, then
\begin{align*}
\ci \partial_t (\phi+\eta) = H(\phi+\eta)(\phi+\eta)-\ci(\phi+\eta)+F.
\end{align*}
Separating the linear and nonlinear contributions, this takes the form:
\begin{align}
\ci \partial_t \eta = \mathcal{L}(\phi)[\eta] + \mathcal{N}(\phi,\eta), \;\text{ where }\; 
\mathcal{L}(\phi)[\eta] = H(\phi)\eta+2\phi\Re(\phi\overline{\eta})- \ci\eta,\label{eq:linear}
\end{align}
and the nonlinear remainder is given explicitly by
\begin{equation*}
    \mathcal{N}(\phi,\eta) = 2\phi|\eta|^2 + \overline{\phi}\eta^2 + |\eta|^2\eta.
\end{equation*}
In spatial dimensions $d \le 3$, the Sobolev embeddings $H^1 \hookrightarrow L^4, L^6$ imply $\|\mathcal{N}(\phi,\eta)\|_{L^2} \le C\bigl(\|\phi\|_{L^\infty} + \|\eta\|_{H^1}\bigr)\|\eta\|_{H^1}^2.$ 
  Since the linearized operator $\mathcal{L}(\phi)$ is only real-linear and not complex-linear ($\mathcal{L}(\phi)[\ci\eta] \neq \ci\mathcal{L}(\phi)[\eta]$), a standard first step in analyzing stability is Bogoliubov-de Gennes (BdG) analysis whereby the system $\partial_t\eta = -\ci \mathcal{L}(\phi)[\eta] $ is split into real and imaginary parts (or equivalently, into conjugate parts) and the spectrum of the resulting complex-linear operator is studied. However, because the operator is non-normal ($\mathcal{L}\mathcal{L}^*\not=\mathcal{L}^*\mathcal{L}$), analysis of the eigenvalues of the BdG operator only establishes a baseline: while instability in the BdG analysis guarantees that the original system is unstable, the converse does not hold. To illustrate this point, consider homogeneous spatial perturbations of the constant solutions, then the determinant  and the trace of the operator that results from the splitting are precisely $ p_3'(|\phi|^2)$ and $-2$, respectively. In both the low- and high-density states,  denoted by $z_{\LD/\HD}$, we have $p_3'(|z_{\LD/\HD}|^2)>0$, ensuring that both eigenvalues have negative real values. Yet, perturbations of the high-density state transiently grow as the numerical range of $-\ci\mathcal{L}(z_\HD)$ extends into the positive half-plane. Indeed, multiplying Eq. \eqref{eq:linear} by $\overline{\eta}$, integrating by parts and considering the imaginary part of the linear terms yields,  to first order accuracy, an expression for the time evolution of the $L^2$-norm of the perturbation:
\begin{align}
 \frac{1}{2} \partial_t \| \eta\|^2 &=  - \|\eta\|^2+2\Im\int
  \Re(\phi\overline{\eta})\phi\overline{\eta}\mathrm{d}x  \nonumber \\
 & = - \|\eta\|^2+2\int \Re(\phi\overline{\eta})\Im(\phi\overline{\eta})\mathrm{d}x\label{eq:initial_perturbation}\\
 & \leq (-1+\|\phi\|_{L^\infty}^2)\|\eta\|^2.\label{eq:numerical_range}
\end{align}
Here, equation \eqref{eq:initial_perturbation} dictates the initial first order growth of the perturbation and Eq. \eqref{eq:numerical_range} gives a bound on the numerical range of the linearized operator $-\ci \mathcal{L}(\phi)$. Since $|z_\HD|^2>2/\sqrt{3}>1$ (cf. Appendix) one finds that there exist spatially homogeneous perturbations of the high-density state that initially grow exponentially with exponent $(-1+|z_\HD|^2)$, in the $L^2$-sense. They are, however, eventually damped by the negative real parts of the eigenvalues, and in sum, the transient growth of small perturbations is not sufficient to escape the high-density state which thus remains stable. Ultimately, the nonlinear dynamics and the non-normal nature of $\mathcal{L}$ restrict the predictive power of the point spectrum analysis of the BdG operator. Additionally, because the system is infinite-dimensional, the possibility of continuous and residual spectra must be considered. The continuous spectrum could be non-empty on unbounded domains, where it is decided by the far-field background. In practice, it is usually computed by inserting a plane-wave ansatz into the operator linearized around this background to find generalized eigenvalues. However, since Eq. \eqref{eq:numerical_range} bounds the numerical range to the left half of the complex plane whenever the density is strictly less than 1, the stability of the continuous spectrum immediately follows whenever the background to which the state decays has a density smaller than 1. As for the residual spectrum, it is empty whenever $\phi$ decays sufficiently fast to the background state. In this case, the linearized operator is a relatively compact perturbation of the asymptotic background linearization. Since the background operator is invertible (with a Fredholm index of zero), this index is preserved under the perturbation.
To capture the complete linear stability picture analytically in an infinite-dimensional setting, pseudospectral analysis, which 
quantifies the resolvent growth and sensitivity associated with the operator's non-normality \cite{trefethen1997pseudospectra}, can be used. In this work, however, we instead complement the BdG stability analysis with direct numerical simulations of the nonlinear equation. With this in mind, we proceed to present the soliton solution and investigate its stability in the following section.

\section{Defocusing bright soliton} \label{section:analysis}

\begin{figure}[H]
    \centering
    \includegraphics[width=1.\linewidth]{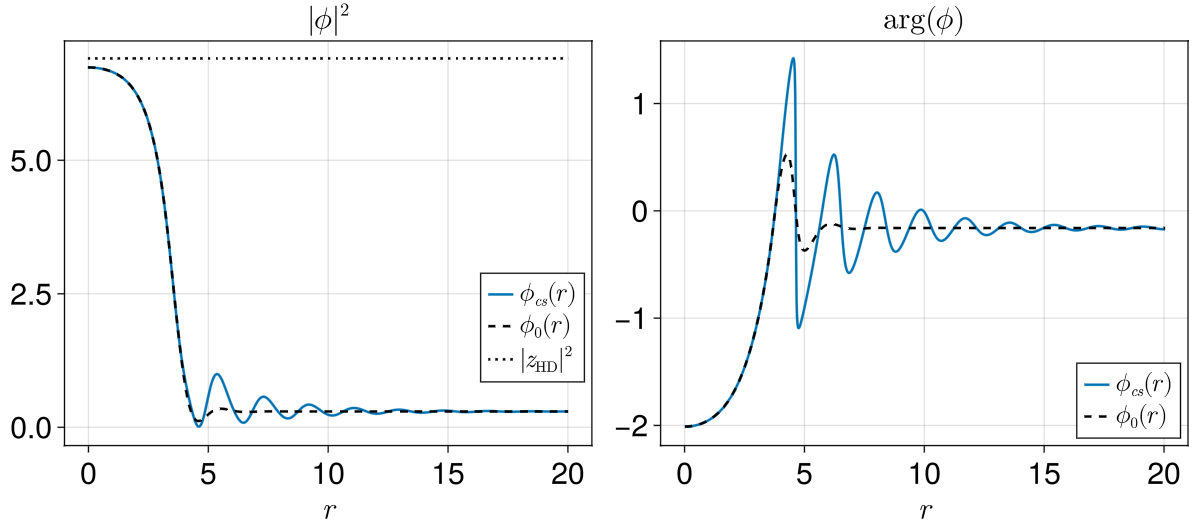}
    \caption{Density and phase of the bright soliton solution to Eq. \eqref{eq:radial} with $F=3.2$ and $d_k = 6.2$ in blue.  The dashed lines represent the initial guess of Eq. \eqref{eq:initial_guess}.   }
    \label{fig:radial_profile}
\end{figure}

\begin{figure}[H]
    \centering
    \includegraphics[width=0.7\linewidth]{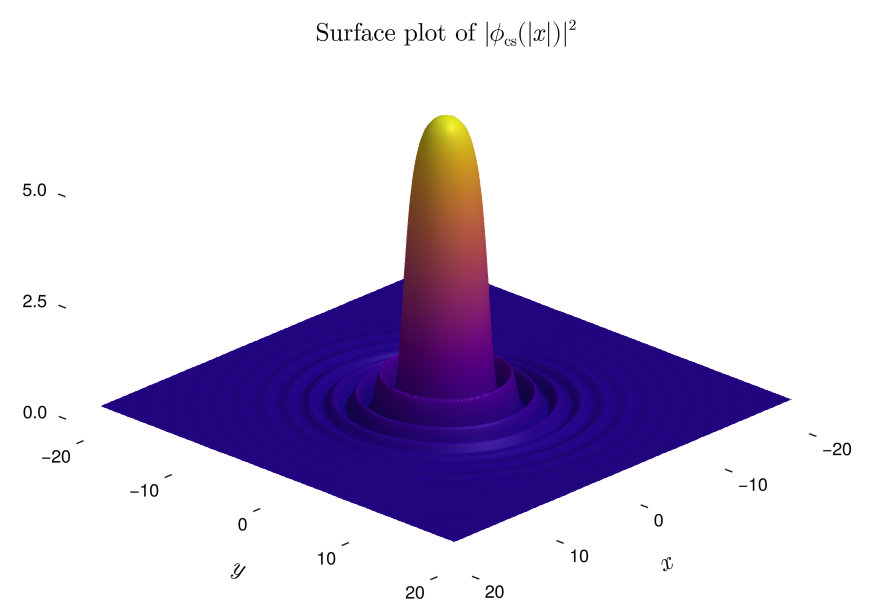}
    \caption{2D surface plot of the bright soliton solution to Eq. \eqref{eq:radial} with $F=3.2$ and $d_k = 6.2$.  }
    \label{fig:surface_plot}
\end{figure}

Since we seek a localized perturbation traveling with the continuous background wave on an unbounded domain, the parameter $k$ can, as discussed in Section \ref{sec:model}, be removed by transitioning to the moving frame. Assuming a stationary ($\partial_t\phi_m=0$) and circularly symmetric state, the governing PDE \eqref{eq:ggpe_phi} further reduces to the following ODE in the radial coordinate $r$
\begin{align}\label{eq:radial}
        0=   \bigg(-\frac{1}{2}\frac{1}{r}\partial_r(r\partial_r) -(d_k+\ci) +|\phi_m|^2\bigg)\phi_m+F.
\end{align}
This equation is completed by the smoothness condition at the origin, $\partial_r\phi_m(0)=0$. For numerical implementation on a truncated domain, an artificial boundary condition $\partial_r\phi_m(R)=0$ is applied at a sufficiently large radius $R$ where the field has decayed to the uniform background. The rate of this decay is exponential in $r$ and precisely discussed in Theorem \ref{thm:exp_decay}. Naturally, the low, intermediate and high density states are all solutions to Eq. \eqref{eq:radial} as described earlier. Intriguingly, we have numerically found a nonuniform radially localized solution with a maximum density that sits just under the stable homogeneous high-density state $|z_\HD|^2$.  The soliton solution is computed by means of a Newton solver (more details later).
The system constantly tries to climb to the stable high-density state, but is held back by the combination of loss, dispersion, and defocusing nonlinearity. This is in natural contrast to the well-known soliton solutions to the focusing driven-dissipative cubic NLSE which overshoot the stable high-density state. Heuristically, one can reason that given the stability of the high-density state, if reached, the dispersion and defocusing nonlinearity would simply spread the high-density state, hence the necessity to slightly undershoot the high-density state. 
Figure~\ref{fig:radial_profile} illustrates an example soliton for $F=3.2$ and $d_k=6.2$, labeled $\phi_\cs$ (blue line), alongside the initial guess used to compute it (dashed line). Although the radial derivative of the phase becomes large, it remains continuous; consequently, there are no topological defects, and the minimum density is $|\phi_\cs|^2 = 0.0014485$. A corresponding surface plot of the density is presented in Fig.~\ref{fig:surface_plot}.


To derive a semi-analytic form that can be used to construct the initial guess, we consider the power series ansatz, 
\begin{align}
    \phi_\text{cs}^\text{core}(r) = \sum_{n=0}^\infty c_nr^{2n},
\end{align} 
which when substituted into Eq. \eqref{eq:radial} yields the following recurrence formula:
\begin{align}\label{eq:recurrence}
    c_{n+1} &= \frac{F}{2}\delta_{0,n}+\frac{1}{2(n+1)^2}\bigg(B_n-(d_k+\ci)c_n \bigg)\\
    B_n &= \sum_{j+k+l=n}c_jc_k\bar c_l.
 \end{align}
Naturally, this power series has a limited radius of convergence, which we estimate using the Cauchy-Hadamard formula,
\begin{align*}
r_* = \bigg(\limsup_{n\rightarrow\infty} |c_n|^{\frac{1}{2n}}\bigg)^{-1}.
\end{align*}
Through previous computation we provide $c_0$  for different $R$ and compute the corresponding radius of convergence $r_*$. These values are listed in Table \ref{tab:c0_values}. In passing it is noted that this soliton was initially identified while investigating the flow set-up in Section \ref{sec:DynamicFormation}, hence the ad-hoc analytical approach with $c_0$ given. For this specific case, Theorem \ref{thm:exp_decay} implies exponential decay to a constant background state for $r\geq 3.16$, it thus becomes possible to glue the power series expansion together with an exponential at an appropriate distance from $r_*$, but after $3.16$. This provides an excellent initial guess with which the traditional Newton method converges, specifically we use:
\begin{align}  \label{eq:initial_guess}
    \phi_0(r) = \begin{cases}
        \sum_{n=0}^{100}c_nr^{2n} & r\leq r_M\\
        (\phi_0(r_M)-z_\LD)e^{\lambda (r-r_M)}+z_\LD & r> r_M
    \end{cases},
\end{align}
where $r_M = 3.7$ and $\lambda = \phi'_0(r_M)/(\phi_0(r_M)-z_\LD)$. A visual comparison of this closed-form expression and the true (numerically converged) solution is shown in Fig \ref{fig:radial_profile}. We compute the maximum value for different $R= 10,20, \infty$ and find $|\phi_{\cs,{10}}|^2(0) = 6.689396 $, $|\phi_{\cs,{20}}|^2=6.721314$, $|\phi_{\cs,\infty}|^2=  6.721246$. We recall $|z_\HD|^2 = 6.896313$, the stationary maximum of the soliton is thus around 2.5\% lower than the stable homogeneous high-density state $|z_\HD|^2$.  The characteristic quadratic convergence of the Newton iteration is tabulated in Table \ref{tab:residual_norms} for the case $R=40$ and a third order finite element discretization with mesh-size $H=1/36$.
\begin{table}[H]
    \centering
    \begin{tabular}{ccc}
        \toprule
        $R$ & $c_0$ & $r_*(c_0)$ \\
        \midrule
        10 & $-1.0499140 - 2.3636998\ci$ & 3.823 \\ 
        20 & $-1.1176362 - 2.3392741\ci$ & 3.925 \\
        40 & $-1.1174903 - 2.3393292\ci$ & 3.940 \\
        \bottomrule
    \end{tabular}
    \caption{Values of $c_0(R)$ and radius of convergence $r_*(c_0)$ for varying computational domains $(0,R)$.}
    \label{tab:c0_values}
\end{table}

\begin{figure}[H]
    \centering
    \includegraphics[width=1.\linewidth]{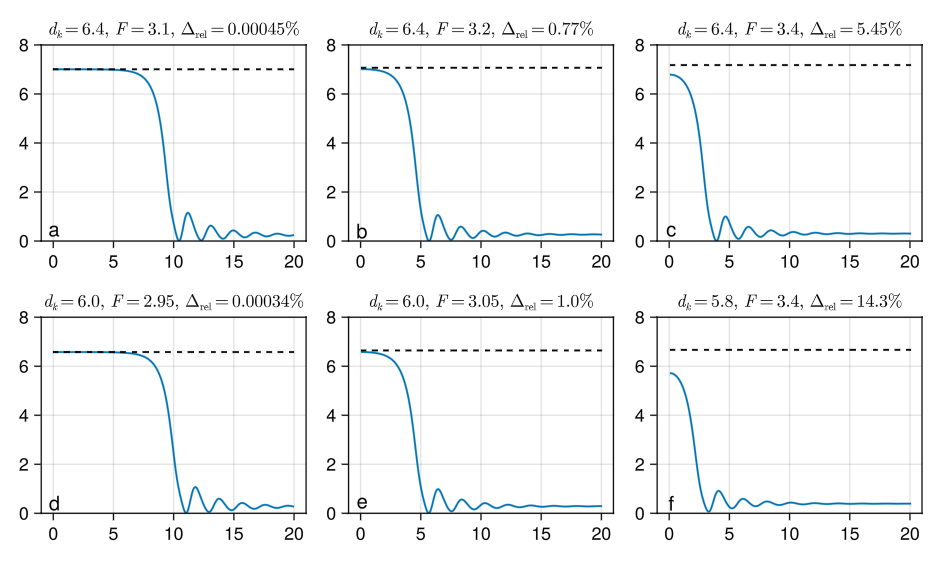}
    \caption{ Density of soliton solutions for different values of $d_k$ and $F$ according to title. Dashed lines denote the corresponding high-density states, with percentages indicating the deviation of the soliton density at $r=0$ from these states, i.e. $\Delta_\text{rel} = (|z_\HD|^2-|\phi_\cs(0)|^2)/|z_\HD|^2.$}
    \label{fig:soliton_samples}
\end{figure}

\begin{table}[H]
    \centering
    \begin{tabular}{c c}
        \toprule
       it & $L^2$-norm of residual \\
        \midrule 
       0 & $6.793814055437$\\
       1 & $1.380557167372$ \\
       2 & $0.197176004973$  \\
       3 & $0.000688137406$  \\
       4 & $0.000000934773$  \\
       5 & $0.000000000016$  \\
        \bottomrule
    \end{tabular}
    \caption{$L^2$-norm of the residuals for the successive Newton-Raphson iterations.}
    \label{tab:residual_norms}
\end{table}
Numerical continuation is performed by using the numerically converged soliton at $d_k = 6.2, F = 3.2$ as an initial guess for the Newton solver to solve Eq. \eqref{eq:radial} on the domain $(0,40)$, while varying $d_k\in (5.8,6.4)$ and $F\in (2.8,3.4)$. Figure \ref{fig:soliton_samples} presents six representative soliton solutions obtained through this process. The subsequent section addresses the stability of these solitons with respect to $d_k$ and $F$.
\subsection{Stability}

We perform a Bogoliubov--de Gennes analysis around the soliton solution $\phi_\cs$. For computational ease, we split the operators into their real and imaginary parts. The resulting real, linearized operator $L$ and the complex operator $\mathcal{L}$ in Eq. \eqref{eq:linear} are related by
\begin{equation}
    \begin{bmatrix} \Re(-\ci\mathcal{L}(\phi_\cs)[\eta]) \\ \Im(-\ci\mathcal{L}(\phi_\cs)[\eta]) \end{bmatrix} 
    = L(\phi_\cs) \begin{bmatrix} \Re(\eta) \\ \Im(\eta) \end{bmatrix}.
\end{equation}
In polar coordinates (cf. Eq.~\eqref{eq:linear}), $L(\phi_\cs)$ separates as
\begin{align*}
    L(\phi_\cs) &= -I + L_r(\phi_\cs) - \frac{1}{2r^2} J \partial_\theta^2,
\end{align*}
where
\begin{align*}
    L_r(\phi_\cs) &= \begin{bmatrix} 
        2\Re(\phi_\cs)\Im(\phi_\cs) & H_r(\phi_\cs) + 2\Im(\phi_\cs)^2 \\ 
        -H_r(\phi_\cs) - 2\Re(\phi_\cs)^2 & -2\Re(\phi_\cs)\Im(\phi_\cs) 
    \end{bmatrix}, \\
    H_r(\phi_\cs) &= -\frac{1}{2r}\partial_r(r\partial_r) + |\phi_\cs|^2 - d_k, 
    \quad\text{and}\quad
    J = \begin{bmatrix} 0 & 1 \\ -1 & 0 \end{bmatrix}.
\end{align*}
We recall that the operator $\mathcal{L}$ is only real-linear, so that eigenvectors of $L$ correspond to eigenvectors of $-\ci\mathcal{L}$ provided the eigenvalue is real. For a general eigenvector of $L$ we use the notation $\boldsymbol{\eta}$. Due to the rotational symmetry of $\phi_\cs$, the eigenpairs of $L$ can be written in the form $(\lambda^m_i,\boldsymbol{\eta}_i^m(r)e^{\ci m\theta})$ and decouple into the following family of eigenvalue problems 
\begin{align}\label{eq:eigenproblem}
    \left( -I +L_r(\phi_\cs)+J\frac{m^2 }{2r^2} \right)\boldsymbol{\eta}_i^m(r) = \lambda^m_i\boldsymbol{\eta}_i^m(r), \quad m \in \mathbb{Z},
\end{align}
subject to the regularity conditions $\partial_r\boldsymbol{\eta}_i^0(0) = 0$ for $m=0$ and $\boldsymbol{\eta}_i^m(0) = 0$ for $m \neq 0$. Because $L(\phi_\cs)$ is a real operator, decomposing any eigenfunction $\boldsymbol{\eta} = \boldsymbol{u} + \ci\boldsymbol{v}$ into its real and imaginary vector parts gives $\Re(\lambda) = \langle L\boldsymbol{u}, \boldsymbol{u}\rangle + \langle L\boldsymbol{v}, \boldsymbol{v}\rangle$. Identifying $\boldsymbol{u}, \boldsymbol{v}$ with complex fields $u, v$ ($\|u\|^2 + \|v\|^2 = 1$)  and applying Eqs.~\eqref{eq:initial_perturbation}--\eqref{eq:numerical_range} to each term yields
\begin{align*}
    \Re(\lambda) = \Im\langle \mathcal{L}u, u\rangle + \Im\langle \mathcal{L}v, v\rangle 
    \le -1 + \int |\phi_\cs(r)|^2 (|u|^2 + |v|^2)\,\mathrm{d}x .
\end{align*}
Hence, $\Re(\lambda_i^m)$ is uniformly bounded by $-1 + \|\phi_\cs\|_{L^\infty}^2$ for all $m$. This integral bound also demonstrates that any potentially unstable mode (where $\Re(\lambda_i^m) \geq 0$) must carry a nonzero fraction of its $L^2$-norm in the soliton core where $|\phi_\cs(r)|^2 \geq 1$. In this bounded core region ($r \leq r_\text{core}$), the centrifugal term $\tfrac{m^2}{2r^2}J$ separates the $\pm\ci$ eigenspaces of $J$ by an $\mathcal{O}(m^2)$ imaginary gap. Because the symmetric part of $L_r(\phi_\cs)$ is a bounded multiplication operator that anticommutes with $J$, it only couples these opposite-frequency subspaces (essentially changing the $\pm\ci\mathcal{O}(m^2)$ gap to $\pm \ci \sqrt{\mathcal{O}(m^4) - \mathcal{O}(\|\phi_\cs\|^4_{L^\infty})}$). This $\mathcal{O}(m^2)$ frequency detuning suppresses the coupling as $m \to \infty$, driving the core eigenvalues toward the uncoupled limit $\Re(\lambda_i^m) \to -1$. Therefore, $\Re(\lambda_i^m) < 0$ for all sufficiently large $m$, and it is possible to bound $\max_{i,m} \Re(\lambda_i^m)$ by solving Eq.~\eqref{eq:eigenproblem} for a finite set of values of $m$.

\begin{figure}[H]
    \centering
    \includegraphics[width=0.9\linewidth]{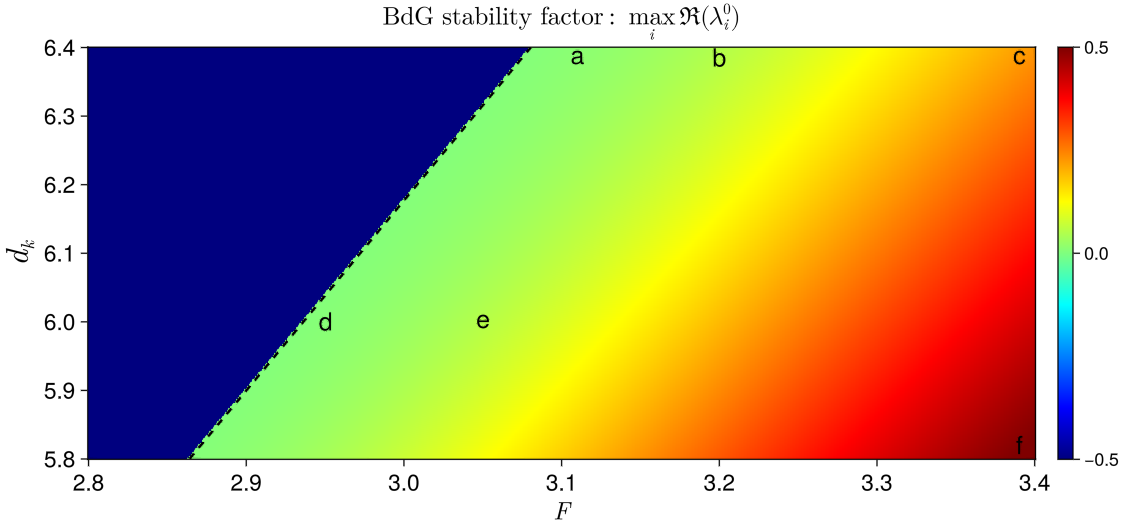}
    \caption{Maximum real part over all eigenvalues for $m=0$ (cf. Eq. \eqref{eq:eigenproblem}) as $d_k$ varies from $5.8$ to $6.4$ and $F$ from $2.8$ to $3.4$.  The dashed line represents the 0.0055 level set. The smallest, yet positive, stability factor is $0.0052$. Letters a through f refer to the solutions illustrated in Fig. \ref{fig:soliton_samples}. The blue trapezoidal region indicates parameter combinations for which the algorithm does not converge to a soliton and defaults to the low-density state. }
    \label{fig:BdG_heatmap}
\end{figure}

The numerical results demonstrate that the eigenvalue with the largest positive real part occurs at $m=0$, corresponding to a purely radial perturbation. There is also a small positive eigenvalue in Table \ref{table:1} for $m=1$, however this is due to boundary truncation artifacts from enforcing $\partial_r \eta(R) = 0$ at finite $R$, as it corresponds to the eigenfunction $\partial_r\phi_\cs$ with a $0$ eigenvalue (the Goldstone translational mode, cf. the Appendix).
For illustrative purposes, consider the soliton in Figure \ref{fig:radial_profile} with parameters $d_k=6.2$ and $F=3.2$. For each $m$, the eigenvalue with the largest real part is strictly real and also has the smallest magnitude. Table \ref{table:1} lists these dominant eigenvalues for $m=0,1,2,3$. 
\begin{table}[H]
\centering
\begin{tabular}{c | c c } 
\multicolumn{3}{c}{$\max_i \Re(\lambda_i^m)$}\\ \hline  \noalign{\vspace{2ex}} 
 & $\Omega = (0,20)$ & $\Omega = (0,40)$    \\ [0.5ex] 
 \hline
$m=0$ & 0.108250 & 0.108585  \\ 
$m=1$ & -0.00033 & 0.000048  \\
$m=2$ & -0.19107 & -0.190448  \\ 
$m=3$ & -0.354497 & -0.355947 
\end{tabular}
\caption{Maximum real value over eigenvalues in Eq. \eqref{eq:eigenproblem} for $m=0,1,2,3$ and computational domains $(0,20)$ and $(0,40)$. The parameter setting is $d_k = 6.2, F = 3.2$. For these values of $m$, it is noted that $|\max_{i} \Re(\lambda^m_i )|=\min_i |\lambda^m_i| $,  
or in other words, the corresponding eigenvalue is real-valued and is the smallest in magnitude.}
\label{table:1}
\end{table}
  Thus, for $d_k = 6.2$ and $F = 3.2$, there exists one unstable mode growing as $e^{0.1086t}$. This unstable radial mode drives the soliton to decay into the background field.  To explore this stability systematically, the BdG stability factor, $\max_i \Re(\lambda_i^0)$, is computed across the parameter domain $(F, d_k) \in (2.8, 3.4) \times (5.8, 6.4)$ using numerical continuation via Newton's method; as in the previous examples in Fig. \ref{fig:soliton_samples}, the computational domain is $(0,40)$. The resulting map is presented as a heatmap in Fig. \ref{fig:BdG_heatmap}.

For the specific solitons (a-f) in Fig. \ref{fig:soliton_samples} we list the BdG stability factors and recall their relative distance to the high-density state in Table \ref{tab:BdG_list}.
\begin{table}[H]
    \centering
    \begin{tabular}{c|c|c|c}
        Label  & $(F,d_k)$ & $\max \Re(\lambda^0_i)$ & $\Delta_\text{rel}$  \\ \hline 
        a & $(3.1,6.4)$ & 0.0096 & 0.00045\%\\
        b & $(3.2,6.4 )$ & 0.051 & 0.77\%\\
        c & $(3.4,6.4)$ & 0.227 & 5.45\%\\
        d & $(2.95,6.0)$ & 0.009 & 0.00034\%\\
        e & $(3.05,6.0 )$ & 0.077 & 1.0\%\\
        f & $(3.4, 5.8)$ & 0.515 & 14.3\%
    \end{tabular}
    \caption{Specific stability factors for sample solitons in Fig. \ref{fig:soliton_samples}.}
    \label{tab:BdG_list}
\end{table}
Table~\ref{tab:BdG_list} reveals an inverse relationship: as the soliton's maximum density approaches the high-density state, the dominant growth rate diminishes. 
\subsubsection{Numerical experiments on stability}
\begin{figure}[H]
    \centering
    \includegraphics[width=1.\linewidth]{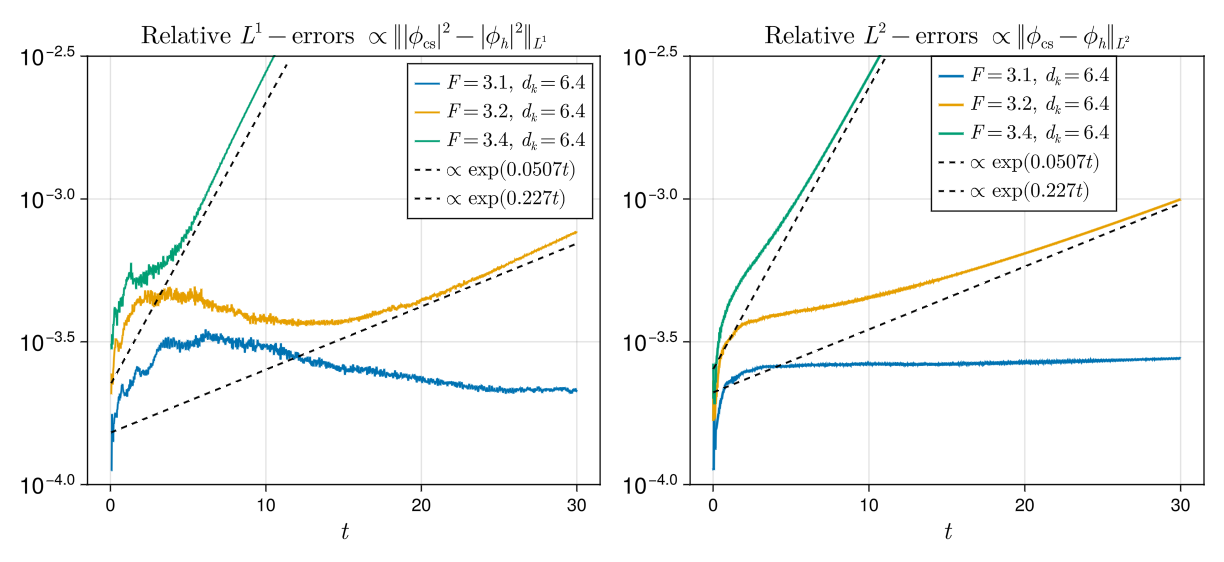}
    \caption{Relative deviation of the time-evolved solution of Eq.~\eqref{eq:numerical_examples} from its initial state for solitons a,b and c in Fig.~\ref{fig:soliton_samples}. }\label{fig:relative_errors}
\end{figure}

In this section, the BdG stability analysis is complemented by solving the full dynamics numerically. We solve the time-dependent equation \eqref{eq:ggpe_phi} with homogeneous Neumann boundary conditions, setting $k=0$, and using the soliton solutions a-c shown in Fig. \ref{fig:soliton_samples} as initial data.  The computational domain is $(-40,40)^2$ and the final computational time is $T=30$. More precisely, we solve
 \begin{align}
     \ci\partial_t\phi &=   \big(-\tfrac{1}{2}\Delta -d_k-\ci +|\phi|^2\big)\phi+F \quad \text{in } \Omega \nonumber \\
     \phi(x,0)&=\begin{cases} \Pi_h(\phi_\cs(|x|)) & |x|<40 \\
         \phi_\cs(40) & |x|\geq 40
     \end{cases}. \label{eq:numerical_examples}
\end{align}
Here, $\Pi_h$ is the nodal interpolant on our FE mesh, $\phi_\cs$ is an exact soliton solution to the radial equation Eq. \eqref{eq:radial} on $(0,40)$. For the time discretization, we employ the implicit midpoint method with time step $\tau = 30/12000= 0.0025$. The relative errors $\|\phi(0,\cdot, t)-\phi_\cs(\cdot)\|_{L^2}/\|\phi_\cs(\cdot)-z_\LD\|_{L^2}$ and $\| |\phi(0,\cdot, t)|^2-|\phi_\cs(\cdot)|^2\|_{L^1}/\||\phi_\cs(\cdot)|^2-|z_\LD|^2\|_{L^1}$ are shown in Fig. \ref{fig:relative_errors}.

As shown in Fig.~\ref{fig:relative_errors}, a large initial spike in error occurs because the numerical abscissa of the linearization is $-1+\|\phi\|_{L^\infty}^2 \approx 6$, see Eq.~\eqref{eq:numerical_range}. This growth is quickly damped, however, as only a single unstable mode possesses an eigenvalue with a positive real part. For the soliton with $d_k = 6.4$ and $F=3.1$ ($\max_i\Re( \lambda_i^0) = 0.0096$), the $L^2$ error shows no visible exponential growth over the time interval $(0,30)$. In contrast, the asymptotic dominance of the most unstable BdG mode causes visible error growth for the solitons with $d_k=6.4$, $F=3.2$ ($\max_i \Re(\lambda_i^0) = 0.051$) and $d_k =6.4$, $F = 3.4$ ($\max_i\Re(\lambda_i^0) = 0.227$). 

We next present an asymptotic analysis of Eq. \eqref{eq:radial}, establishing a condition for the exponential decay of $\phi_\cs$ to the low-density state. This result mathematically justifies gluing the core solution to an exponentially decaying tail in Eq. \eqref{eq:initial_guess}.

\begin{theorem}[Exponential decay of $\phi_\cs$ to $z_{\LD}$]\label{thm:exp_decay} 
Let $\phi_\cs$ be a soliton solution to Eq.~\eqref{eq:radial} on $(0, R)$ with homogeneous Neumann boundary conditions $\partial_r \phi_\cs(0) = \partial_r \phi_\cs(R) = 0$. Denote $h(r) = \phi_\cs(r) - z_{\LD}$, $\theta_h(r) = \arg(h(r))$, and $\theta_{\LD} = \arg(z_{\LD})$. Suppose there exist constants $\alpha > 0$, $r_{\text{decay}} > 0$, and $K > 0$ such that $\|h\|_{L^\infty([r_{\text{decay}}, R])} \le K$ and, for all $r \in [r_{\text{decay}}, R]$,
\begin{equation}\label{eq:apost_bound}
    0 < \alpha < 1 - |z_{\LD}|^2 \sin\bigl(2(\theta_{\LD} - \theta_h)\bigr) - |z_{\LD}||h|\sin(\theta_{\LD} - \theta_h).
\end{equation}
Then there exist constants $C > 0$ and $\gamma > 0$, depending only on $\alpha, r_{\text{decay}}, K, d_k,$ and $|z_{\LD}|$ (and in particular independent of $R$), such that $|h(r)| \le C e^{-\gamma (r - r_{\text{decay}})}$ for all $r \in [r_{\text{decay}}, R]$.
\end{theorem}

\begin{remark}
    The above inequality is naturally met as  $|h|$ becomes small enough under the condition $|z_\LD|<1$.  In fact, Eq. \eqref{eq:apost_bound} is implied by the following stronger uniform amplitude bound on $h$:
 \begin{align}
|\phi_\cs-z_\LD|\leq\frac{1}{|z_\LD|}-|z_\LD|-\epsilon, \text{ for some }\epsilon>0 .\label{eq:assumption_exp_decay} 
 \end{align}
\end{remark}

\begin{proof}
Let $\phi_\text{cs}(r) = z_\LD +h(r)$. Since $\phi_\text{cs}$ and $z_\LD$ solve Eq. \eqref{eq:radial}, $h$ satisfies:
\begin{align}\label{eq:h}
0 = \left(-\frac{1}{2}\frac{1}{r}\partial_r(r\partial_r)-(d_k+\ci)+|z_\LD|^2\right)h+ (2\Re(z_\LD\bar h)+|h|^2)(z_\LD+ h) 
\end{align}
For an arbitrary radius $r\in(0,R)$, we multiply the above equation by $s\bar{h}(s)$ (using $s$ as a dummy  variable for integration), integrate by parts from $r$ to $R$, and take the imaginary part. Note that the boundary term at $R$ vanishes due to the boundary condition, and the boundary term evaluated at $r$ introduces a factor of $r$:
\begin{align*} 
0 &= \frac{1}{2}r\Im\left(\bar h(r)\partial_r h(r)\right) -\Im(d_k+\ci)\int_r^R | h|^2 s \mathrm{d}s+\Im\int_r^R (2\Re(z_\LD\bar h)+| h|^2)z_\LD\bar h s \mathrm{d}s \\ 
&= \frac{1}{2}r\Im\left(\bar h(r)\partial_r h(r)\right) +\int_r^R \bigg(-| h|^2+ 2\Re(z_\LD\bar h)\Im(z_\LD\bar h)+| h|^2\Im(z_\LD\bar h)\bigg)s \mathrm{d}s \\ 
&=\frac{1}{2}r\Im\left(\bar h(r)\partial_r h(r)\right) +\int_r^R \bigg(-1+ \frac{2\Re(z_\LD\bar h)\Im(z_\LD\bar h)}{| h|^2}+\Im(z_\LD\bar h)\bigg)| h|^2 s \mathrm{d}s. 
\end{align*}
Rearranging the last equation yields the integral balance:
\begin{align} \label{eq:phase_balance}
\int_r^R \bigg(1- \frac{2\Re(z_\LD\bar h)\Im(z_\LD\bar h)}{| h|^2}-\Im(z_\LD\bar h)\bigg)| h|^2 s \mathrm{d}s = \frac{1}{2}r\Im\left(\bar h(r)\partial_r h(r)\right). 
\end{align}
Let $C(s)$ denote the expression in the parentheses and write $h$ in polar form as $h=\sqrt{\rho_h}e^{\ci\theta_h}$, so that $\Im\big(\bar h(r)\partial_r h(r)\big) = \rho_h\partial_r\theta_h$. Then Eq. \eqref{eq:phase_balance} can be written:
\begin{align}
    r \rho_h(r)\theta_h'(r) = 2 \int_r^R C(s)\rho_h(s)s\,\mathrm{d}s\label{eq:theta'}.
\end{align}
 Before proceeding, we make the following observation regarding the  positivity of the density $\rho_h $:
\begin{quote}
    \textit{Observation:} If there exists some $r_0 \geq r_\text{decay}$ such that $|h(r_0)| = 0$, then the right-hand side of Eq. \eqref{eq:phase_balance} vanishes at $r_0$. Because $C(s)>0$, the left-hand integral forces $h(s) = 0$ for all $s \in [r_0, R]$. Picard-Lindelöf's theorem applied to Eq. \eqref{eq:h} with $h(R)=\partial_rh(R)=0$, implies $h = 0$ everywhere, corresponding to the trivial constant state $\phi_\text{cs} = z_\LD$.  Thus, for any non-trivial solution, $\rho_h(r) > 0$ for all $r \geq r_\text{decay}$. Note that while $\rho_h > 0$ ensures $\theta_h'$ avoids singularities for any fixed $R$, it does not prevent $\theta_h'$ from growing arbitrarily large as $\rho_h \to 0$, an issue we will address shortly. 
\end{quote}
Consider therefore an $r\geq r_\text{decay}$ so that $C(s) > \alpha>0$ for all $s \geq r_\text{decay}$ and $\rho_h>0$. By introducing $M(r) = \int_r^R\rho_h(s) s \mathrm{d}s $ and noting $\partial_r M(r) = -\rho_h(r)r $, the equation \eqref{eq:theta'} can be compactly written:
\begin{align}
    \alpha  M(r) \leq -\frac{1}{2}M'(r) \theta_h'(r).\label{eq:theta'_Gronwall}
\end{align}
Grönwall's inequality now yields
\begin{align}
    M(r) \leq M(r_\text{decay})\exp\bigg(-2\alpha\int_{r_\text{decay}}^r \frac{1}{\theta_h'}\mathrm{d}s \bigg).
\end{align}
The strict exponential decay of the mass integral $M(r)$ follows immediately if $\theta_h'(r)$ is uniformly bounded above ($\theta_h' \leq K_\theta$), as this ensures the integral in the Grönwall exponent grows at least linearly. However, at this point this cannot be established. We rewrite Eq. \eqref{eq:h} more compactly as 
\begin{align} \label{eq:radial_h}
-\frac{1}{2}\Delta_rh + V(r)h = 0,    
\end{align}
where the effective potential is
\begin{align}
V(r) &= -(d_k+\ci) + |z_\LD|^2 + 2\Re(z_\LD\bar{h}) + |h|^2 + \big(2\Re(z_\LD\bar{h}) + |h|^2\big)\frac{z_\LD}{h} \nonumber \\
 &= -(d_k+\ci) + 2|z_\LD|^2 + 2\Re(z_\LD\bar{h}) + |h|^2 + z_\LD^2 e^{-2\ci\theta_h} + z_\LD\bar{h}.\label{eq:effective_potential}
\end{align}
Taking the real part of the corresponding equation for the density $\rho_h = |h|^2$ yields
\begin{align}\label{eq:radial_rho}
\frac{1}{2}\Delta_r\rho_h = |\partial_r h|^2 + 2\Re(V(r))\rho_h.    
\end{align}
With the polar decomposition, $|\partial_r h|^2 = \frac{(\rho_h')^2}{4\rho_h} + \rho_h(\theta_h')^2 \geq \rho_h(\theta_h')^2$. Eq. \eqref{eq:radial_rho} gives the inequality: 
\begin{align} \label{eq:rho_radial}
\frac{1}{2}\Delta_r\rho_h \geq \Big( (\theta_h'(r))^2 + 2\Re(V(r)) \Big)\rho_h. 
\end{align}
 This shows two mechanisms at play, if the phase rotation is slow, the Grönwall exponent grows linearly and forces the mass integral $M(r)$ to decay. On the other hand, if the phase rotation is fast, the $(\theta_h')^2$ term acts as a massive repulsive potential, forcing the density $\rho_h(r)$ to decay via the maximum principle. The rigorous justification of this heuristic is rather technical. In a first step, to avoid any pointwise bounds on $\theta_h'$, we integrate Eq. \eqref{eq:radial_rho} to obtain:
\begin{align}\label{eq:integral_eq}
    -\frac{1}{2}r \rho_h'(r) = \int_r^R s |\partial_s h|^2 \, \mathrm{d}s + \int_r^R 2 \Re(V) \rho_h s \, \mathrm{d}s.
\end{align}
We note that the quadratic growth in $|h|$ in Eq. \eqref{eq:effective_potential} allows the lower bound
\begin{align}
    \Re(V(r)) \geq -d_k - \frac{5}{4}|z_\LD|^2 =:-C_V.
\end{align}
Using $M'(r) = -r\rho_h(r)$, we have $M''(r) = -\rho_h(r) - r\rho_h'(r)$, meaning $-\frac{1}{2}r\rho_h'(r) = \frac{1}{2}M''(r) - \frac{1}{2r}M'(r)$. Furthermore, the kinetic term satisfies the polar lower bound $|\partial_s h|^2 \geq \rho_h(\theta_h')^2$. With this, Eq. \eqref{eq:integral_eq} translates to the inequality:
\begin{align}\label{eq:M_ineq_1}
    \frac{1}{2}M''(r) - \frac{1}{2r}M'(r) \geq \int_r^R s \rho_h(s) (\theta_h'(s))^2 \, \mathrm{d}s - 2 C_V M(r).
\end{align}
Recall from Eq. \eqref{eq:theta'} that $s \rho_h(s) \theta_h'(s) \geq 2\alpha M(s)$. By applying the Cauchy-Schwarz inequality, one finds that $\int_r^R s \rho_h (\theta_h')^2 \mathrm{d}s \geq \frac{4\alpha^2 W(r)^2}{M(r)}$, where $W(r) := \int_r^R M(s) \mathrm{d}s$. Substituting this into Eq. \eqref{eq:M_ineq_1} and multiplying by $2M$, we arrive at a purely scalar differential inequality:
\begin{align}\label{eq:diff_M}
    MM''\geq \frac{1}{r}MM'+8\alpha^2W^2-4C_VM^2.
\end{align}
It will be useful to define the relative decay rate $v(r) = -W'(r)/W(r) = M(r)/W(r)$. Note that a slowdown in the decay of $M(r)$ forces $v(r)$, i.e., $M(r)$ relative to its remaining accumulated tail, strictly toward zero. Therefore, it must be shown that the length of any spatial interval where $v(r)$ drops below a certain threshold is strictly bounded by a universal constant.
While this is trivial for a fixed $R$ since the monotonicity of $M(r)$ implies $W(r) \leq M(r)(R-r)$, forcing $v(r) \geq \frac{1}{R-r} \to +\infty$  as $r\rightarrow R$, the challenge lies in proving this rebound occurs independent of $R$. To this end, we introduce the following functional
\begin{align}
    E(r) = \frac{M(r) M'(r)}{W(r)^2}\leq 0.
\end{align}
Substituting Eq. \eqref{eq:diff_M} and $W'(r) = -M(r)$ into the derivative of $E$ yields:
\begin{align}
    E'(r) &\ge \frac{(M')^2 + 8\alpha^2 W^2 - 4C_V M^2}{W^2} + \frac{1}{r}\frac{MM'}{W^2} + 2\frac{M^2 M'}{W^3} \\
    &= \frac{(M')^2}{W^2} + 2\frac{M^2 M'}{W^3} + \frac{1}{r}E(r) + 8\alpha^2 - 4C_V\frac{M^2}{W^2}.
\end{align}
Recalling that $v = M/W \ge 0$ and $E/v = M'/W \le 0$, we can express this in terms of the relative decay rate as
\begin{equation}
    E'(r) \ge \left(\frac{E}{v}\right)^2 + 2\left(\frac{E}{v}\right)v^2 + \frac{1}{r}E(r) + 8\alpha^2 - 4C_V v^2.
\end{equation}
Applying Young's inequality to both mixed terms for $r \ge r_{\text{decay}}$, namely
\begin{align*}
    2\left(\frac{E}{v}\right)v^2 \ge -\frac{1}{2}\left(\frac{E}{v}\right)^2 - 2v^4
    \quad \text{and} \quad
    \frac{1}{r}E(r) = \left(\frac{E}{\sqrt{2}v}\right)\left(\frac{\sqrt{2}v}{r}\right) \ge -\frac{1}{4}\left(\frac{E}{v}\right)^2 - \frac{v^2}{r_{\text{decay}}^2},
\end{align*}
gives
\begin{equation}\label{eq:dEbound}
    E'(r) \ge \frac{1}{4}\left(\frac{E}{v}\right)^2 + 8\alpha^2 - 2v^4 - 4\tilde{C}_V v^2,
\end{equation}
where $\tilde{C}_V = C_V + \frac{1}{4r_{\text{decay}}^2}$.
Now let us define a small threshold $\delta_0 > 0$ such that $2\delta_0^4 + 4\tilde C_V \delta_0^2 < 4\alpha^2$ and suppose further that the system falls into the “trap” where $v(r) \leq \delta_0$, then
\begin{align}
    E'(r) \geq \frac{1}{4}\bigg(\frac{E}{\delta_0}\bigg)^2+4\alpha^2.
\end{align}
Even if $E$ starts infinitely negative, it will reach $0$ in a finite length and this length does not depend on $R$. Indeed, 
\begin{align}
L \le \int_{E_\text{start}}^{E_\text{end}} \frac{1}{\frac{E ^2}{4\delta_0^2} + 4\alpha^2} dE,
\end{align}
so that maximally,
\begin{align}\label{eq:Lmax}
L_\text{max} = \int_{-\infty}^{0} \frac{1}{\frac{u^2}{4\delta_0^2} + 4\alpha^2} du  = \frac{\pi \delta_0}{2\alpha }.
\end{align}
The maximum width of any such ``dip'' where $v(r) \le \delta_0$ is therefore bounded by $L_{\max}$, completely independent of $R$. Furthermore, $v(r)$ cannot repeatedly dip below $\delta_0$ without accumulating a fixed positive integral during the intervening excursions. To see this, define a strictly larger threshold $\delta_* > \delta_0$ by $2\delta_*^4 + 4\tilde{C}_V \delta_*^2 = 8\alpha^2$. By inequality \eqref{eq:dEbound}, whenever $v(r) \le \delta_*$, we have $E'(r) \ge \frac{1}{4}(E/v)^2 \ge 0$. Consequently, across any sequence of dips ($v \le \delta_0$) and minor excursions ($\delta_0 < v \le \delta_*$) that do not exceed $\delta_*$, $E(r)$ is monotonically non-decreasing and satisfies $E'(r) \ge \frac{1}{4}(E/\delta_0)^2 + 4\alpha^2$ on the dip set. Integrating this differential inequality over the union of all consecutive dips that occur before $v(r)$ next reaches $\delta_*$ shows that their combined spatial length cannot exceed $L_{\max}$, as $E(r) < 0$ everywhere. 

Conversely, whenever an excursion does reach $\delta_*$, passing from $v(r_1) = \delta_0$ to $v(r_2) = \delta_*$, the identity $v'(r) = E(r)/v(r) + v(r)^2 < v(r)^2$ implies $v(r) > v'(r)/v(r)$, which integrates to
\[
\int_{r_1}^{r_2} v(s)\,\mathrm{d}s > \int_{r_1}^{r_2} \frac{v'(s)}{v(s)}\,\mathrm{d}s = \ln\!\left(\frac{\delta_*}{\delta_0}\right) > 0.
\]
Thus, over every cycle between successive visits to $\delta_*$, the total length of all intervals where $v(r) \le \delta_0$ is at most $L_{\max}$, while each climb to $\delta_*$ contributes at least $\ln(\delta_*/\delta_0)$ to the integral of $v(r)$ (and any remaining intervals where $v(r) > \delta_0$ contribute at least $\delta_0$ per unit length). It follows that there exist universal constants $\lambda > 0$ and $C_0 > 0$, independent of $R$, such that $\int_{r_{\text{decay}}}^r v(s)\,\mathrm{d}s \ge \lambda (r - r_{\text{decay}}) - C_0$. Integrating $v(r) = -W'(r)/W(r)$ directly yields $W(r) \le C_1 W(r_{\text{decay}}) e^{-\lambda(r - r_{\text{decay}})}$. To bound the prefactor $W(r_{\text{decay}})$ independently of $R$, choose $L > 0$ such that $C_1 e^{-\lambda L} \le \frac{1}{2}$. By the monotonicity of $M$,
\begin{align*}
     \frac{1}{2}W(r_{\text{decay}}) \le W(r_{\mathrm{decay}}) - W(r_{\mathrm{decay}} + L) = \int_{r_{\text{decay}}}^{r_{\text{decay}}+L} M(s)\,\mathrm{d}s \le L M(r_{\text{decay}}).
 \end{align*}
 (This holds trivially if $r_{\text{decay}} + L \ge R$.) For $r \ge r_{\text{decay}} + 1$, monotonicity then gives $M(r) \le \int_{r-1}^r M(s)\,\mathrm{d}s \le W(r-1) \le 2L C_1 e^{\lambda} M(r_{\text{decay}}) e^{-\lambda(r - r_{\text{decay}})}$. Choosing $L_2 \ge 1$ so that $2L C_1 e^{\lambda} e^{-\lambda L_2} \le \frac{1}{2}$ similarly yields
\begin{align*}
    \frac{1}{2}M(r_{\text{decay}}) \le M(r_{\text{decay}}) - M(r_{\text{decay}} + L_2) = \int_{r_{\text{decay}}}^{r_{\text{decay}}+L_2} s\rho_h(s)\,\mathrm{d}s \le K^2 \int_{r_{\text{decay}}}^{r_{\text{decay}}+L_2} s\,\mathrm{d}s,
\end{align*}
so $M(r_{\text{decay}})$, and hence $W(r_{\text{decay}})$, are bounded independently of $R$. Consequently, $M(r) \le C_2 e^{-\lambda(r - r_{\text{decay}})}$ with $C_2$ independent of $R$. Finally, since Eq.~\eqref{eq:radial_rho} implies $(-\Delta_r - 4C_V)\rho_h \le 0$, standard local elliptic boundedness for subsolutions transfers the exponential decay of $M(r)$ to a pointwise bound $|h(r)| \le C e^{-\gamma(r - r_{\text{decay}})}$ for all $r \in [r_{\text{decay}}, R]$, with $C, \gamma > 0$ independent of $R$.

\end{proof}
\begin{remark}[Distance to homogeneous states]\label{remark:dist}
Setting $c_0 = z_\HD$ in the power-series recurrence Eq. \eqref{eq:recurrence} yields $c_n = 0$ for all $n \ge 1$ by induction. Hence, the condition $\phi_\cs(0)\not=z_\HD$ follows.
\end{remark}

\begin{figure}[H]
    \centering
    \includegraphics[width=0.5\linewidth]{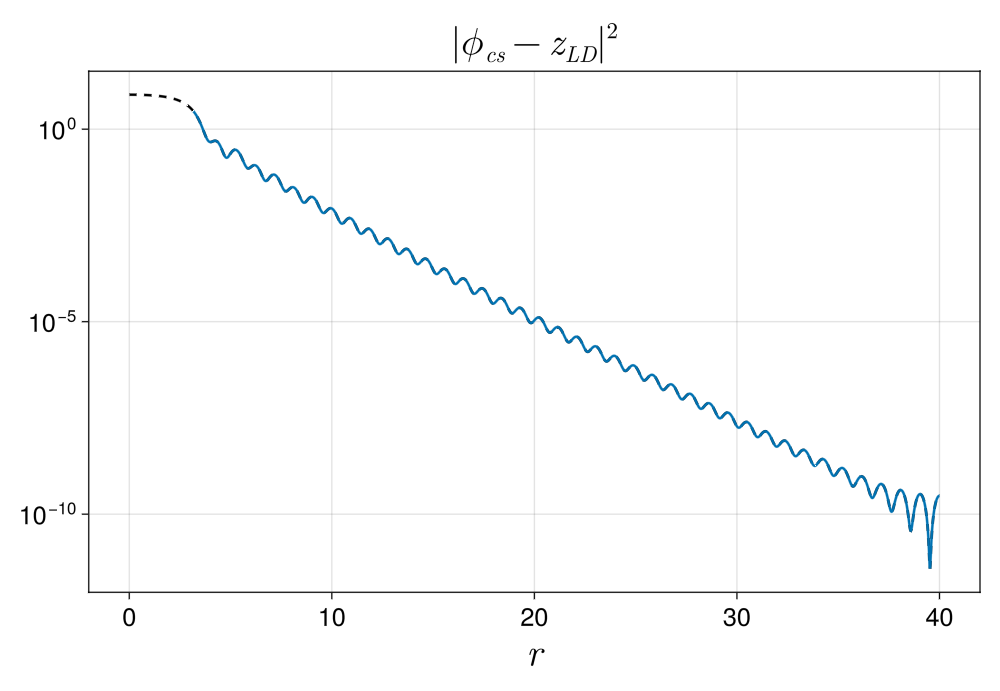}
    \caption{Decay of $|\phi_\cs(r)-z_\LD|^2$. Exponential decay in $r$ is predicted to happen at $r\geq3.16$, at which point the dashed line becomes full. The periodic modulation in $|\phi_{\cs} - z_{\LD}|^2$ reflects the non-normal phase-sensitive damping of the rotating tail, with minima occurring where $\arg(h) - \theta_\LD \equiv \frac{\pi}{4} \pmod{\pi}$.} 
    \label{fig:decay_in_r}
\end{figure}

\begin{remark}[Asymptotic Bessel decay profile]
    While Theorem \ref{thm:exp_decay} establishes a strict exponential upper bound for the decay of the perturbation $h(r)$, the exact asymptotic profile includes an additional geometric attenuation factor characteristic of 2D radial equations. As $r \to \infty$, the theorem guarantees that $|h| \to 0$. Linearizing Eq. \eqref{eq:radial_h} by discarding $\mathcal{O}(|h|^2)$ terms yields:
    \begin{align*}
        \frac{1}{2}\Delta_r h \approx (2|z_\LD|^2 - d_k - \ci) h + z_\LD^2 \bar{h}.
    \end{align*}
    Because of the $z_\LD^2 \bar{h}$ term, the phase of $h$ continues to rotate, and the equation must be treated as a real-linear coupled system for $(h, \bar{h})^T$. The characteristic matrix of this system has complex conjugate eigenvalues:
    \begin{align*}
        \kappa_\pm = 2|z_\LD|^2 - d_k \pm \ci\sqrt{1 - |z_\LD|^4}.
    \end{align*}
    Diagonalizing this system yields decoupled modes that satisfy the modified Bessel equation of order zero, $\Delta_r w_\pm - 2\kappa_\pm w_\pm = 0$. The complex decay parameters $\lambda_\pm = \sqrt{2\kappa_\pm}$ dictate the far-field behavior via the modified Bessel function of the second kind, $K_0(\lambda_\pm r)$. Using its asymptotic expansion, we recover the precise tail behavior:
    \begin{align*}
        h(r) \sim \frac{C_+}{\sqrt{r}} e^{-\lambda_+ r} + \frac{C_-}{\sqrt{r}} e^{-\lambda_- r}.
    \end{align*}
    Thus, the exponential envelope $e^{-\Re(\lambda_+) r}$ derived in the proof is asymptotically modulated both by spatial oscillations (dictated by $\Im(\lambda_\pm)$) and the $1/\sqrt{r}$ geometric factor stemming from the radial Laplacian. Finally, it is noted that though it may be tempting to modify the initial guess of Eq. \eqref{eq:initial_guess} with such a factor, this leads only to a negligible improvement. 
\end{remark}
For the specific case $(F = 3.2,d_k = 6.2)$ of Fig. \ref{fig:radial_profile} which is used to derive the initial guess in Eq. \eqref{eq:initial_guess}, the bound in Eq. \eqref{eq:assumption_exp_decay} holds for  $r\geq3.41$, whereas the bound in \eqref{eq:apost_bound} is valid already for $r\geq3.16$, cf. Fig. \ref{fig:decay_in_r}.

\section{Soliton excitation of metastable intermediate-density wakes} \label{sec:DynamicFormation}
\begin{figure}[H]
    \vspace{-10pt} 
    \begin{subfigure}[t]{0.48\textwidth}
        \centering
        \includegraphics[width=\linewidth]{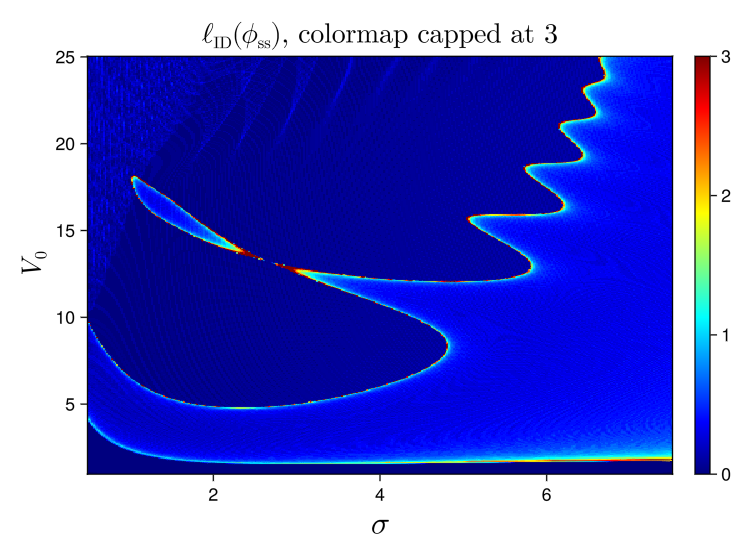}
        \caption{Heatmap representing extent of intermediate density for different parameters of the potential.}\label{fig:1d_high_HD_start}
    \end{subfigure}\hfill
      \begin{subfigure}[t]{0.48\textwidth}
        \centering
        \includegraphics[width=\linewidth]{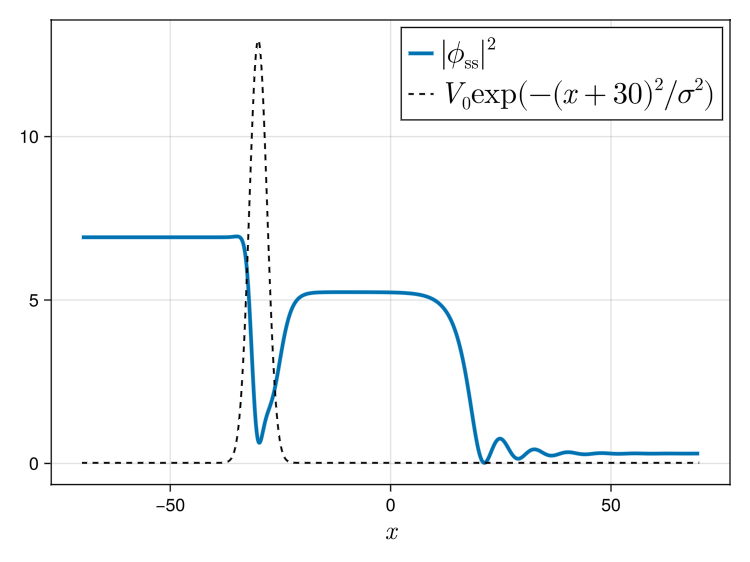}
        \caption{Solution in the cusp region showing the stalled switching wave due to flow past the Gaussian potential with $ \sigma = 2.86, V_0=12.922$.}  \label{fig:steady_state}
    \end{subfigure}
    \vspace{-8pt} 
    \caption{1D steady-state flow past a Gaussian potential.}
     \vspace{-10pt} 
\end{figure}

Following the work of \cite{Aft1d}, we investigate the steady-state 1D flow past a Gaussian potential $V(x)$, governed by the equation:
\begin{align}
0 &=\big(-\tfrac{1}{2}\Delta -\ci k\cdot\nabla -d_k+V(x)-\ci +|\phi_\sss|^2\big)\phi_\sss+F,\label{eq:phi_ss_V}
\end{align}
on the computational domain $\Omega = (-70, 70)$. The system is subject to a Dirichlet boundary condition upstream, $\phi_\sss(-70) = z_\HD$, and a homogeneous Neumann boundary condition downstream, $\partial_x\phi_\sss(70) = 0$. Fixing the parameters $F = 3.2$, $k = 6.4$, and $d_k = 6.2$ ($D = 26.68$), we take the Gaussian potential to be $V(x) = V_0 \exp(-(x+30)^2/\sigma^2)$, characterized by the parameter vector $\mu_V = (\sigma, V_0) \in \mathbb{R}^2$. Under these conditions, the homogeneous steady-state densities are $\rho_\LD = 0.284$, $\rho_\ID = 5.22$, and $\rho_\HD = 6.90$. At precisely tuned critical values in $\mu_V$-space, the flow transitions across $V(x)$ into an inherently unstable intermediate-density state. This state persists as an extended spatial plateau of length $\ell_\ID(\phi) := \int\chi\big( ||\phi|^2-\rho_\ID|<0.01{\rho_\ID}\big)\mathrm{d}x$ before decaying to the low-density state (Fig.~\ref{fig:steady_state}). Remarkably, the critical set illustrated in Fig. \ref{fig:1d_high_HD_start} exhibits singular cusp geometries (indicated in bright red). Inside these cusps, the high-$\ell_\ID$ region broadens substantially, rendering the intermediate-density plateau more robust against small parameter fluctuations.

\begin{figure}[H]
\centering
    \includegraphics[width=0.9\linewidth]{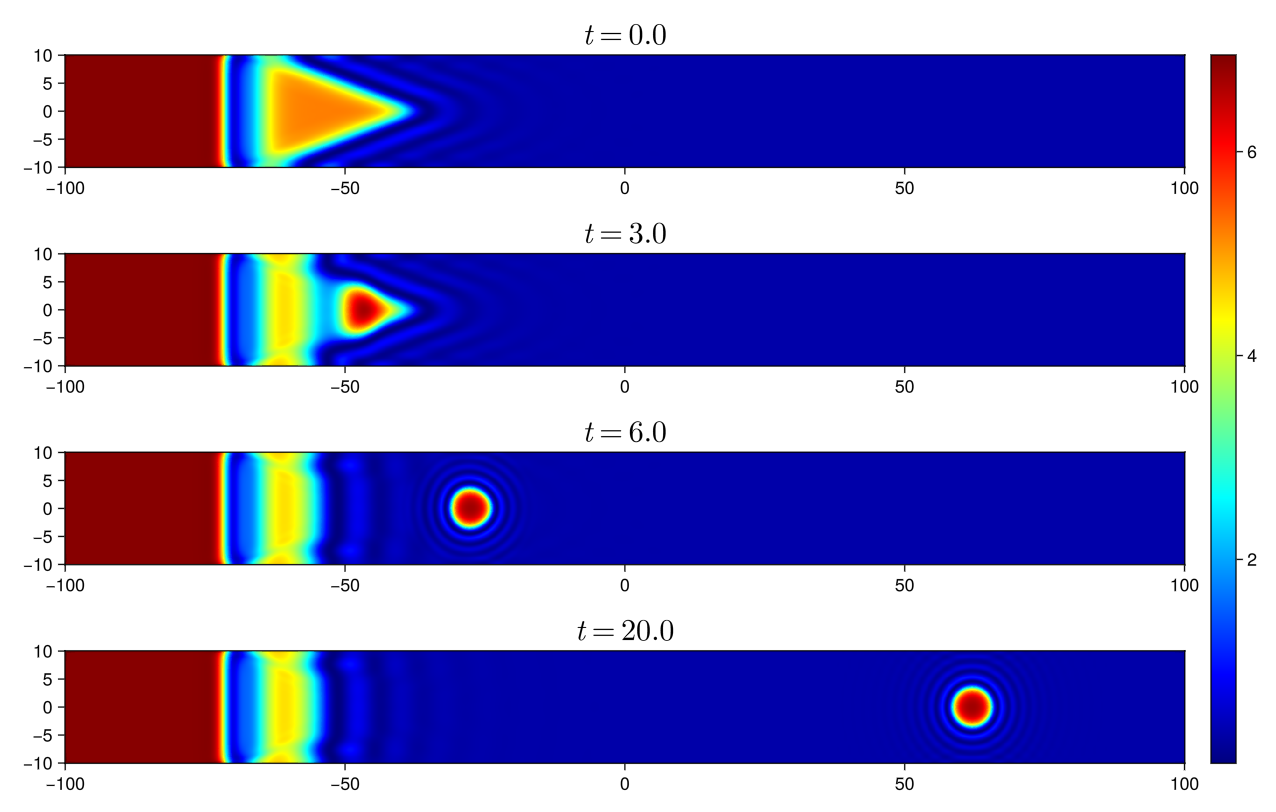} 
    \caption{Density $|\phi(x,y,t)|^2$ illustrating the excitation of a soliton from a steady-state flow.}
    \label{fig:2d_soliton}
\end{figure}

Extending the 1D potential configuration to 2D by applying a smooth transverse cutoff in $y$ produces a triangular intermediate-density wake. Upon perturbation, this wake spontaneously sheds the radially symmetric bright soliton of Fig. \ref{fig:surface_plot} that propagates downstream. We note that because our Bogoliubov-de Gennes analysis shows the structure possesses exactly one unstable radial mode ($m=0$), its stable manifold has codimension one. To dynamically excite this metastable state without it immediately decaying or expanding, the system must be placed exactly on this stable manifold. We achieve this by using the secant method to tune a single continuous parameter—the transverse cutoff width—identifying the critical value $\sigma_y = 11.2135$ required to project the flow onto this manifold. Specifically, the steady-state is computed by solving Eq. \eqref{eq:phi_ss_V} on the domain $\Omega = (-100,100)\times(-10,10)$
with 
\begin{align*} & k = [6.4,0],\quad  d_k = 6.2, \quad  F = 3.2, \quad  V_\sss(x,y) = V_0e^{-(x+70)^2/\sigma_x^2}\frac{1}{1+(y/\sigma_y)^{10}},\\ & \sigma_x = 2.86,\quad V_0 = 12.922,\quad \sigma_y = 11.2135, \end{align*} 
and subject to the  boundary conditions
\begin{align}
    \phi_\sss(x,y) &= z_{\HD} &&(x,y)\in \Gamma:= \{(x,y)\in \partial\Omega:x = -100\}\ \nonumber \\
    \nabla_n \phi_\sss &= 0   && (x,y)\in \partial \Omega\setminus\Gamma.
\end{align}
Then, with the same boundary conditions and given $\phi_0 = \phi_\sss$, solve until time $T=20$,
\begin{align*}
     \ci\partial_t\phi &=   \big(-\tfrac{1}{2}\Delta -\ci k\cdot\nabla -d_k+(1.05V_\sss)-\ci +|\phi|^2\big)\phi+F\\
     \phi(x,y,0)&= \phi_0.
\end{align*}
In other words, the potential amplitude is increased by 5\% at $t=0$. The solution at different times is shown in Fig. \ref{fig:2d_soliton}.

\section{Conclusion}
In this work, we have demonstrated the existence and dynamic formation of exponentially localized bright traveling-wave solutions in the (2+1)D driven-dissipative defocusing cubic Nonlinear Schrödinger Equation. Existing in the bistable regime, these structures are two-dimensional radial generalizations of platicons, characterized by a maximum density that remains precisely below the stable homogeneous high-density state.   Spectral analysis of the Bogoliubov-de Gennes operator and direct nonlinear simulations reveal that while these circular solitons are stable against azimuthal perturbations, they possess a dominant unstable radial mode that dictates their ultimate decay or expansion. However, by tuning the system parameters toward the boundary of the existence domain, the soliton's peak density closely approaches the high-density state and the growth rate of this unstable mode becomes vanishingly small. Consequently, these solitary waves act as robust, long-lived metastable structures. Furthermore, we demonstrated a dynamical mechanism for their excitation from a steady-state flow past a potential barrier in a finite-width channel. By mapping the parameter space of the one-dimensional Gaussian profile, we identified singular cusp geometries that support an extended, more robust intermediate-density wake. Extending this configuration to a finite-width 2D channel and tuning the transverse cutoff width $\sigma_y$ to project the flow onto the soliton's codimension-one stable manifold allows a small amplitude perturbation to pinch off the metastable wake, shedding a localized bright soliton that propagates downstream. While this demonstrates dynamical accessibility numerically, practical experimental realization would likely require operating closer to the existence boundary, where the radial instability growth rate is smaller and the sensitivity to parameter tuning is reduced.

\section*{Appendix}
\appendix
\section{Constant solutions}
The constant density solutions to Eq. \eqref{eq:ggpe_phi} can readily be computed analytically by noting that $ z \in \C$ is a solution to the equation provided
\begin{align*}
    -F = \big(\frac{|k|^2}{2}-D-\ci+|z|^2\big)z.
\end{align*}
This translates to the following polynomial equation in $\rho:= |z|^2$ when considering the absolute value squared:
\begin{align} 
    F^2 &= \left(\big(\rho-(D-\frac{|k|^2}{2})\big)^2 +1 \right)\rho \nonumber \\
     & =    \big( (\rho-d_k)^2+1)\rho \label{eq:poly}:=p_3(\rho), 
\end{align}
where the shorthand notation $d_k = D-\tfrac{1}2|k|^2$ was introduced. In this form, it becomes apparent that a necessary condition for there to be 3 real-valued solutions is $d_k=(D-\tfrac{1}{2}|k|^2)>\sqrt{3}$, since this implies two distinct zeros of the derivative of the polynomial $p_3(\rho)$. In the bistable regime, two of the three solutions are stable, namely the low-density state and the high-density state. There is also an unstable intermediate-density state, $z_\ID$, which must lie between the zeros of the derivative of the polynomial in $\rho$ on the right-hand side of the equation \eqref{eq:poly},
\begin{align}
   |z_\LD|^2<\frac{2d_k}{3} - \frac{1}{3}\sqrt{d_k^2-3 } < |z_\ID|^2 < \frac{2d_k}{3} + \frac{1}{3}\sqrt{d_k^2-3 }<|z_\HD|^2.\label{eq:rhoID-bound}
\end{align}
By minimizing the lower and upper bounds, one finds $1<|z_\ID|^2$ and $2/\sqrt{3}<|z_\HD|^2$.

\section{Goldstone mode}

Differentiating Eq. \eqref{eq:radial} with respect to $r$ and letting $\eta = \partial_r \phi_\cs$ yields:
\begin{align}
     -\frac{1}{2}\bigg(\Delta_r (\phi_\cs') - \frac{1}{r^2}\phi_\cs'\bigg) - (d_k + \ci)\eta + 2|\phi_\cs|^2\eta + \phi_\cs^2\overline{\eta} = 0,
\end{align}
or equivalently
\begin{align}
\left(-\frac{1}{2}\Delta_r - d_k + |\phi_\cs|^2 + \frac{1}{2r^2}\right)\eta + 2\phi_\cs\Re(\phi_\cs\overline{\eta}) - \ci\eta = 0.
\end{align}
Comparing this expression to the complex linearization in Eq.~\eqref{eq:linear} evaluated for a specific angular momentum mode, we recognize that the operator acting on $\eta$ is exactly the radial Bogoliubov--de Gennes operator for $m=1$. In other words, $\eta = \partial_r \phi_\cs$ is an exact eigenfunction of the $m=1$ eigenvalue problem (Eq.~\eqref{eq:eigenproblem}) with eigenvalue $\lambda = 0$. 

Physically, this zero-mode (Goldstone mode) is a direct consequence of the continuous spatial translational symmetry of the original homogeneous PDE \eqref{eq:ggpe_phi}. An infinitesimal translation of the radially symmetric soliton in the $x$- or $y$-direction yields a perturbation proportional to $\partial_x \phi_\cs = \cos(\theta)\partial_r \phi_\cs$ or $\partial_y \phi_\cs = \sin(\theta)\partial_r \phi_\cs$. Since these shifts exhibit an angular dependence of $e^{\pm \ci \theta}$, their radial profile, $\partial_r \phi_\cs$, naturally belongs to the $m=\pm 1$ eigenspaces. The eigenvalue is exactly zero because a simple translation of the soliton is a neutral operation that neither grows nor decays. 

In our numerical stability analysis (cf. Table \ref{table:1}), the eigenvalue with the largest real part for $m=1$ is remarkably close to zero but not identically zero. This is a standard numerical artifact introduced by truncating the domain to $r \in (0, R)$ and imposing the artificial boundary condition $\partial_r \eta(R) = 0$, which weakly breaks the exact translational invariance of the infinite domain.
\section*{Acknowledgment}
The authors are grateful to Prof. Amandine Aftalion, Prof. Alberto Bramati and Dr. Killian Guerrero for introducing them to the subject, and for their time and numerous discussions during an earlier, related project that inspired the present work. Any errors, omissions, or conclusions herein are solely those of the authors.

\bibliographystyle{plain} 
\bibliography{references}
\end{document}